\documentclass[
 reprint,
superscriptaddress,
amsmath,amssymb,
aps,
]{revtex4-2}

\usepackage{graphicx}
\usepackage{dcolumn}
\usepackage{bm}
\usepackage{xcolor}
\usepackage{hyperref}
\usepackage{comment}   

\begin{document}

\preprint{APS/123-QED}

\title{A high-power solid-state continuous-wave vacuum ultraviolet laser \\for \textsuperscript{229}Th nuclear clocks}

\author{Keerthan Subramanian} 
\affiliation{QUANTUM, Institut für Physik, Johannes Gutenberg-Universität Mainz, Mainz 55128, Germany}
\author{Jack F. Doyle}
\affiliation{JILA, NIST and University of Colorado, Department of Physics, University of Colorado, Boulder, CO 80309, USA}
\author{Tian Ooi}
\affiliation{JILA, NIST and University of Colorado, Department of Physics, University of Colorado, Boulder, CO 80309, USA}
\author{Konstantin Herb}
\affiliation{JILA, NIST and University of Colorado, Department of Physics, University of Colorado, Boulder, CO 80309, USA}

\author{Sergey Vasilyev}
\affiliation{IPG Photonics Corporation, 377 Simarano Drive, Marlborough, MA 01752, USA}
\author{Igor Moskalev}
\affiliation{IPG Photonics Corporation, 377 Simarano Drive, Marlborough, MA 01752, USA}
\author{Mike Mirov}
\affiliation{IPG Photonics Corporation, 377 Simarano Drive, Marlborough, MA 01752, USA}
\author{Victor Churikov}
\affiliation{IPG Photonics Corporation, 377 Simarano Drive, Marlborough, MA 01752, USA}
\author{Viktor Sukharev}
\affiliation{IPG Photonics Corporation, 377 Simarano Drive, Marlborough, MA 01752, USA}
\author{Evgeny Galenin}
\affiliation{IPG Photonics Corporation, 377 Simarano Drive, Marlborough, MA 01752, USA}
\author{Georgiy Seryogin}
\affiliation{IPG Photonics Corporation, 377 Simarano Drive, Marlborough, MA 01752, USA}
\author{Dan Perlov}
\affiliation{IPG Photonics Corporation, 377 Simarano Drive, Marlborough, MA 01752, USA}
\author{Igor Samartsev}
\affiliation{IPG Photonics Corporation, 377 Simarano Drive, Marlborough, MA 01752, USA}
\author{Stephan Hannig}
\affiliation{Agile Optic GmbH, Braunschweig 38110, Germany}

\author{Lars von der Wense} 
\affiliation{QUANTUM, Institut für Physik, Johannes Gutenberg-Universität Mainz, Mainz 55128, Germany}
\author{Jun Ye}
\email{ye@jila.colorado.edu}
\affiliation{JILA, NIST and University of Colorado, Department of Physics, University of Colorado, Boulder, CO 80309, USA}

\date{\today}
\begin{abstract}

The laser excitation of the \textsuperscript{229}Th nucleus and the first demonstrations of a solid-state nucleus disciplined optical clock mark the beginning of a new era in fundamental physics and precision metrology. Current demonstrations are limited by the available clock laser power and order of magnitude improvements are necessary to reach predicted performance. In this work we address this problem by demonstrating highest powers at this wavelength to date with a compact all solid-state continuous-wave (CW) vacuum ultraviolet (VUV) laser. Intracavity second harmonic generation is performed using an optical cavity resonant at the fundamental wavelength of 296.8~nm. Nonlinear nature of the frequency conversion process is verified by the quadratic scaling of the VUV power at 148.4~nm with the fundamental power at 296.8~nm. A maximum VUV power of {${(152\pm26)~\textrm{$\mu$W}}$} is obtained with a conversion efficiency of {${(3.75\pm0.13) \times 10^{-6}~\mu\textrm{W/mW}^2}$}. The consequences of this work for the performance of the solid-state \textsuperscript{229}Th nuclear clock and coherent driving of the nuclear transition in a crystal are presented. This work reaches the highest CW laser powers at 148.4~nm known to the authors to date,which is expected to not only impact optical clocks, precision metrology and fundamental physics, but also the development of high-power short-wavelength solid-state lasers.

\end{abstract}

\maketitle

\section{\label{sec:intro}Introduction}
The unusually low nuclear isomer energy of $8.4~\textrm{eV}$ above the ground state in \textsuperscript{229}Th\cite{kroger1976features} and its application towards the realization of a nuclear clock\cite{peik2003nuclear} have led to several breakthroughs in the last decade. Starting with the direct observation of this elusive nuclear isomer\cite{vonderwense2016direct}, its radiative decay\cite{kraemer2023observation} and its laser excitation\cite{tiedau2024laser,elwell2024laser,zhang2024frequency}, experiments have recently culminated in the realization of a solid-state nuclear clock\cite{toscani2026thorium,huang2026nuclear}. These developments are poised to not only influence the next generation of time and frequency standards\cite{ludlow2015optical,kozlov2018highly}, but also have implications for fundamental physics\cite{peik2021nuclear}.

While four-wave-mixing (FWM) in pulsed lasers was initially successful in finding the transition due to large linewidths of around 10~GHz\cite{tiedau2024laser,elwell2024laser} and kHz-linewidth VUV frequency combs resolved the quadrupole structure arising from electric field gradients in the crystal\cite{zhang2024frequency}, these approaches were not ideal for the development of a narrow linewidth clock laser with high spectral energy density. Despite a single mode of the frequency comb having linewidths smaller than the inhomogenous broadening in a crystal environment, only one out of nearly $10^5$ such modes contributes to the laser excitation and has limited powers on the order of 1~nW. 

Recent progress in the development of continuous wave (CW) lasers at vacuum ultraviolet (VUV) wavelengths of 148.4~nm has worked towards addressing this void. An all solid-state second harmonic generation (SHG) scheme in random quasi-phase matched (RQPM) SBO\cite{lal2025continuous} has demonstrated 1~nW of power and was used for spectroscopy\cite{morawetz2026cwspectroscopy} as well as the demonstration of a solid-state nuclear clock\cite{toscani2026thorium}. More recent demonstrations with RQPM SBO have demonstrated similar powers at the nW level\cite{wu2026continuous,wang2026continuous}. A resonant FWM approach in Cd vapor\cite{xiao2026continuous} has achieved $10~\mu\textrm{W}$ of power and was also used to demonstrate a nuclear clock\cite{huang2026nuclear} . While proof-of-principle demonstrations in periodically poled crystals like PPBMF have been demonstrated, the maximum achieved powers were $48~\textrm{pW}$ with a potential to reach $10~\mu\textrm{W}$\cite{subramanian2026generation}. The available clock laser power along with number of thorium nuclei in the crystal ultimately determine the fractional frequency instability of a solid-state nuclear clock and limits the performance of current demonstrations at the $10^{-12}$ to $10^{-13}/\sqrt{\tau/s}$ level\cite{toscani2026thorium,huang2026nuclear}. The powers also limit the ability to coherently drive the nuclear transition in a solid-state environment as the $T_2$ dephasing timescale determined by the inhomogenous broadening in the crystal dictates the needed Rabi frequencies. While SBO indeed has a large nonlinear coefficient among crystals suitable for frequency doubling into the VUV\cite{shao2020pushing}, demonstrations with RQPM are crystal sample specific and has limited utility in terms power scaling. Despite BMF being amenable to periodic poling due to its ferroelectric nature, its orders of magnitude smaller nonlinearity\cite{villora2009birefringent} make it harder to scale the VUV power. Cd-vapor approaches are expected to scale to powers beyond $100~\mu\textrm{W}$ by increasing the fundamental powers, improving phase matching and using cavity enhanced FWM. The vapor cell approaches make it challenging to realize compact solid-state nuclear clocks where \textsuperscript{229}Th could be used as a dopant in the nonlinear crystal used for VUV generation\cite{morgan2025proposal}.

In this work, we use an intracavity SHG process to generate CW light at 148.4~nm reaching the largest known powers to date. Our approach provides a deterministic power scalable solution and future improvements are expected to result in at least 3 orders of magnitude higher powers. In addition, the nonlinear nature of the process is demonstrated through the quadratic power scaling characteristic of the SHG process. The long term stability of the VUV laser is also studied. In the following sections the optical setup is first presented before elaborating on the results and discussing future power improvements. Finally the implications of this work for the performance of solid-state nuclear clocks and coherent driving of the nuclear transition are presented.
\section{\label{sec:optical_setup}Optical setup}
\begin{figure}
    \centering
    \includegraphics[width=0.6\linewidth]{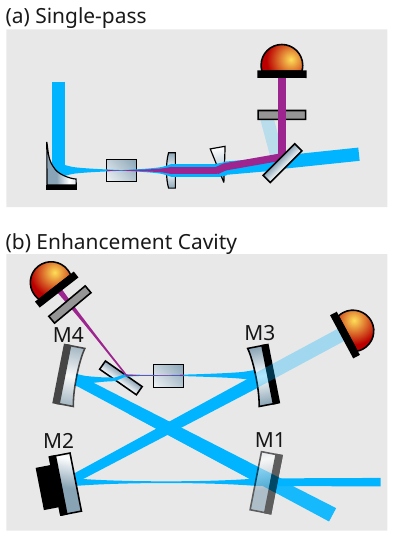}
    \caption{\textbf{Optical setup.} 148.4~nm laser light (purple) is produced by frequency doubling of 296.8~nm light (blue) from a commercial continuous wave laser source. (a) Preliminary tests with the crystal are performed in a single pass setup in order to find the optimal crystal angle and temperature for the frequency conversion process. The setup consists of a parabolic mirror for focusing the laser beam on to the crystal, a temperature controlled rotational crystal mounting stage, a lens for collimation, a prism  and dichroic mirror for separating the VUV from the fundamental light and a VUV bandpass filter before the detector. (b) After the preliminary tests, the crystal is mounted in an enhancement resonator which has a bowtie configuration consisting of a plane incoupling mirror (M1) of reflectivity $90.04~\%$, a high-reflectivity (HR) plane piezo mirror (M2) and two HR concave mirrors with 75~mm radius of curvature (M3 and M4). More details on the cavity are provided in Appendix~\ref{app:cavity_design}. The nonlinear crystal is mounted on a stage with a heating element. A dichroic element is used right after the crystal before M4 to separate the fundamental 296.8~nm and the resulting VUV radiation at 148.4~nm. A sequence of two filters is used to suppress the background radiation from 296.8~nm light before the power of the 148.4~nm light is measured.}
    \label{fig1:optical_setup}
\end{figure}

The overall optical scheme for the frequency conversion process is shown in Figure~\ref{fig1:optical_setup}. A commercial laser at 296.8~nm is used as the light source for the SHG process. The frequency doubling crystal was developed and grown at IPG Photonics Corp~\cite{mirov2026ultra}. Preliminary experiments are performed with the frequency doubling crystal in single-pass in order to determine the optimal angle and temperature for the process. The crystal is then inserted into an enhancement resonator in bowtie configuration for subsequent measurements. The cavity has a similar design as in \cite{subramanian2026generation} with an improved outcoupling scheme using a dichroic mirror enabling a smaller focal spot at the crystal. The cavity incoupling mirror has a reflectivity of $90.4\%$ resulting in a finesse nearly of 25 and enhancement factor of 7.54 with the crystal. The cavity is stabilized by a Hänsch-Couillaud lock~\cite{hansch1980laser} and more details about the design parameters are provided in Appendix~\ref{app:cavity_design}. VUV light that is generated at the crystal and out-coupled using the dichroic mirror is detected using a CsI-coated PMT (Hamamatsu R1081).

The enhancement cavity is placed in a vacuum chamber since VUV light is otherwise absorbed within a few mm under air. The chamber is continuously purged with an ozone/oxygen mixture containing {$6~\%$} ozone by weight at a background pressure of around $5 \times 10^{-3} \textrm{mbar}$. At these background pressures, the absorption of the VUV radiation is calculated to be less than $1.8~\%$ before reaching the detector. Ozone purging was found to be necessary as in its absence the VUV power was found to drop by more than $75~\%$ within a few minutes. The intense UV and the VUV radiation is expected to cause cracking of hydrocarbons which end up as a carbon layer on the optical surfaces as well as damage oxide coatings both of which result in degradation of both the intracavity and VUV powers. This concomitant reduction in powers has been observed in the present work and previous experiments generating VUV light by SHG\cite{subramanian2026generation} and XUV frequency combs\cite{zhang2020noncollinear} . Other approaches have used nitrogen flooding of the chamber up to atmospheric pressures so that the outgassing of hydrocarbons in prevented in the first place\cite{lal2025continuous}.

\section{Results}
\begin{figure}
    \centering
    \includegraphics[width=0.95\linewidth]{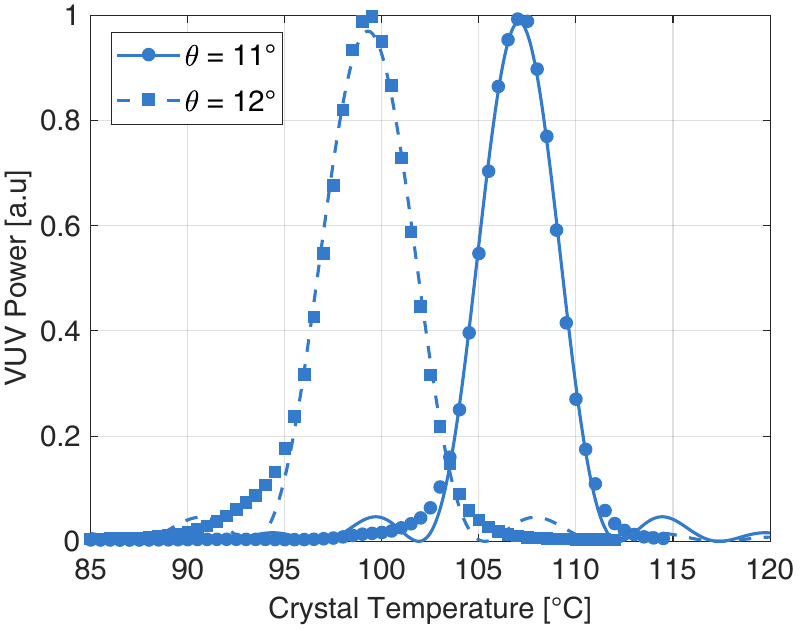}
    \caption{\textbf{Angle and temperature dependence of VUV power.} The laser input alignment can be optimized to yield maximum VUV power at different temperatures. The data points are the experimental measurements and the lines are fits to a sinc\textsuperscript{2} function. Shown here are two angles, $\theta = 11^o$ (circular points, solid line) and $\theta = 12^o$ (square points, dashed line), where $\theta$ denotes the angle between the input laser and the vector perpendicular to the crystal face.}
    \label{fig2:temp_scan}
\end{figure}

The conversion efficiency of an SHG process scales as $\textrm{sinc}^2(\Delta k L/2)$ where $L$ is the effective crystal length. We empirically optimize the conversion efficiency by tuning the temperature and the incidence angle. In Figure \ref{fig2:temp_scan}, we measure this temperature dependent VUV output at two different beam propagation angles. 
Around the maximum, a linear dependence of $\Delta k$ on temperature is assumed and a $\textrm{sinc}^2$ function is fit to the data.

\begin{figure}
    \centering
    \includegraphics[width=0.95\linewidth]{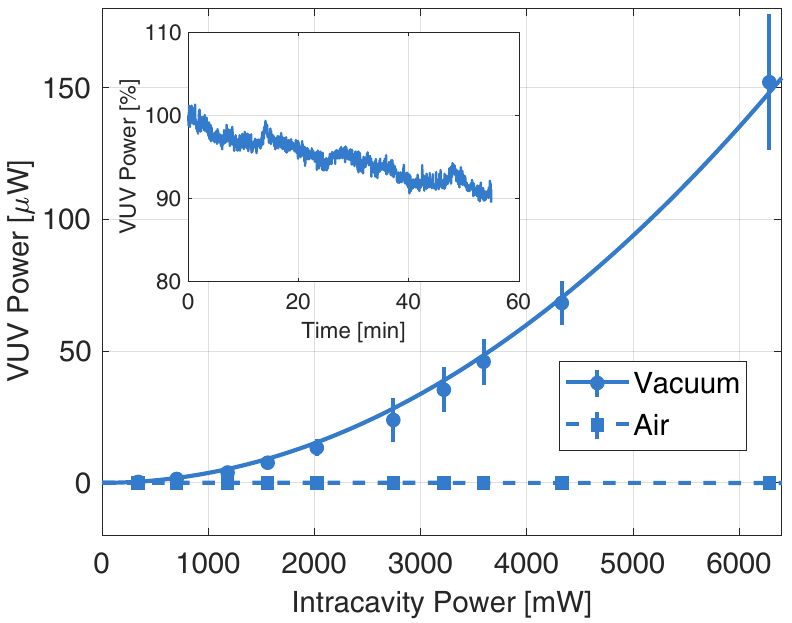}
    \caption{\textbf{Quadratic scaling of VUV power.} The fundamental intracavity power is varied and the resulting VUV power is measured using a photomultiplier tube (PMT). Using the transmission factors of the bandpass filters and the reflectivity of the dichroic the VUV power generated at the crystal is inferred. The circular data points are this experimentally inferred values at the crystal under vacuum ($5\times10^{-3}~\textrm{mbar}$ under ozone purging) with the error bars denoting the standard deviation of the measured power and the solid line is a quadratic fit. The absorption of VUV radiation due to oxygen and ozone at this background pressure of ${5\times10^{-3}~\textrm{mbar}}$ is ${1.8~\%}$ before reaching the detector ${\sim15~\textrm{mm}}$ away. The quadratic scaling of the VUV power confirms that the measured power on the PMT is indeed due to a frequency doubling process and a resulting conversion efficiency of {${(3.754\pm0.129) \times 10^{-6}~\mu\textrm{W/mW}^2}$} is obtained, where the error bar indicates $95\%$ confidence intervals from the fit. On the contrary, a measurement under air (square data points with dashed quadratic fit) does not register any VUV light on the detector since the VUV light is absorbed completely by oxygen in air (at atmospheric pressures) before reaching the detector. The quadratic scaling under vacuum and lack of measured power under air confirm the frequency doubling process resulting in VUV light. The stability of the VUV light is shown in the inset. Over a period of ${\sim 55}$~mins, a drop of ${\sim 10.5~\%}$ in VUV power is measured. However, during the same period the fundamental intracavity power does not drop  and only fluctuates by ${\sim0.73~\%}$. The exact cause for this reduction of only the VUV power is currently not understood and requires further investigation in the future.}
    \label{fig3:fund_vs_vuv}
\end{figure}

 In Fig. 3, we demonstrate the quadratic scaling~\cite{boyd2008nonlinear} of VUV power as a function of fundamental power incident on the crystal. We measure the VUV power on the PMT as the input power to the cavity is varied. From this, the VUV power at the crystal is inferred taking into account the filter transmission and dichroic reflection coefficients for 148.4~nm light. The intracavity power is inferred from the characterization of the enhancement factor based on finesse measurements (see Appendix~\ref{app:cavity_characterization}). The results are shown in Fig.~\ref{fig3:fund_vs_vuv} under vacuum (circle, solid line) and air (square, dashed line). As the intracavity fundamental power $P_1$ is increased, the SHG output $P_2$ scales quadratically as $P_2 = \eta P_1^2$, where $\eta$ is the conversion efficiency. A quadratic fit to the data points for measurements under vacuum yields {${\eta = {(3.75\pm0.13) \times 10^{-6}~\mu\textrm{W/mW}^2}}$} with the error bar indicating $95\%$ confidence intervals for the fit, which is the highest for any solid-state nonlinear conversion to 148.4~nm ever measured known to the authors. However, higher conversion efficiencies have be achieved at longer VUV wavelengths in {NH\textsubscript{4}B\textsubscript{4}O\textsubscript{6}F}~\cite{zhang2026vacuum}. We obtain a slightly lower conversion efficiency of approximately {$\eta = 1.0 \times 10^{-6}~\mu\textrm{W/mW}^2$} in single-pass which can be attributed to a less optimal focusing parameter and lower transverse mode quality. Consequently, the maximum achieved VUV power of {${(152\pm26)~\textrm{$\mu$W}}$} is the highest that a CW laser source at VUV wavelengths has delivered to date. The error bar indicates the standard deviation of the measured power. The same measurement performed in air does not yield any signal on the PMT and confirms that we indeed generate VUV light which is completely absorbed by air before reaching the detector around $\sim 15~\textrm{mm}$ away. 

We now present the long-term stability of the VUV source over the timescale of an hour in the inset of Figure \ref{fig3:fund_vs_vuv}, during which the VUV power drops by $10.5\%$. For the situation with continuous ozone purging shown in the inset of Figure \ref{fig3:fund_vs_vuv}, the fundamental intracavity power does not drop and its variation is only $0.73~\%$. Hence, the exact mechanism of VUV power decline is currently not understood and needs further investigation. Notwithstanding this decline, previously stabilities have only been measured over shorter timescales and lower powers\cite{lal2025continuous,subramanian2026generation}. 

\section{Discussion and Outlook}
While the VUV powers reached in this work are orders of magnitude better than what solid-state approaches have so far achieved, this is clearly a first demonstration with significant power improvements expected in the future. A longer crystal with $L = 10~\textrm{mm}$ would lead a factor of 10 improvement in power from the longer crystal length and a larger Boyd-Kleinman factor. Currently the internal losses in the cavity are dominated by Fresnel reflection from the uncoated surfaces of the crystal. With a Brewster-cut or anti-reflection coated crystal these losses can be reduced and the cavity finesse can be further improved without jeopardizing the impedance matching for the cavity, enabling an improvement of at least a factor of 10 in VUV power. A newer version of the cavity with a smaller focus at the crystal is under development which could improve the performance for shorter crystals such as the one currently used in this work resulting in an improvement by a factor of 10 from the smaller focal spot and 2 to 3 from improvement of the Boyd-Kleinman parameter $\xi$.

In the recent demonstrations of \textsuperscript{229m}Th solid-state nuclear clocks, fractional frequency instabilities of {$3\times10^{-12}/\sqrt{\tau}$}\cite{toscani2026thorium} and {$5\times10^{-13}/\sqrt{\tau}$}\cite{huang2026nuclear} were achieved, with $\tau$ averaging time in s. In the former work the VUV power incident on the Th:CaF\textsubscript{2} crystal was less than 1~nW at Th doping concentrations of $6.6\times 10^{15}~\textrm{mm}^{-3}$. Despite larger VUV powers of $10~\mu \textrm{W}$ in the latter, a lower doping concentration of $8\times10^{13}~\textrm{mm}^{-3}$ resulted in only a factor of 10 improvement in fractional frequency instability. At VUV powers demonstrated in the present work and with the high concentration crystal used in \cite{ooi2026frequency}, the projected fractional frequency instability is $2\times10^{-15}/\sqrt{\tau}$. With a clear path for power scaling presented in this work, which is already underway, at least a further order of magnitude reduction in fractional frequency instability can be expected bringing it closer to state-of-the-art atomic clocks\cite{oelker2019demonstration,marshall2025high}. 

Beyond these improvements to clock operation, higher powers could enable coherent driving of the nuclear transition. With powers achieved in this work, a beam focused to waist-radius of $10~\mu \textrm{m}$ would result in a Rabi-frequency of 0.21~kHz, and with further power improvements suggested this could be increased to 11~kHz\cite{vonderwense2020theory}. This is comparable to linewidths of 30~kHz in Th:CaF\textsubscript{2} crystals currently investigated and future developments with ThF\textsubscript{4} are anticipated to reduce the inhomogenous broadening down to few kHz \cite{ooi2026frequency}. On the other hand, for single trapped ions the Rabi frequencies resulting from the achieved powers are already $3\times10^4$ times faster than the excited state linewidth given by 0.114~mHz and should be sufficiently fast to drive the transition coherently.

In conclusion, a solid-state CW VUV laser at 148.4~nm based on intracavity second harmonic generation in a solid state crystal was demonstrated to achieve a $1.5\times10^5$ fold improvement in the VUV powers generated using other nonlinear crystals. This is also a 15 fold improvement over the  previous record CW VUV laser power. The temperature and input alignment dependence, quadratic power scaling, and long-term stability of the VUV source were investigated. This demonstrated power level is poised to significantly improve the performance of \textsuperscript{229}Th nuclear clocks.

\begin{acknowledgments}
This work performed at JILA is funded by the DARPA (HR0011-25-3-0140), the Army Research Office (W911NF-25-1-0244), DOE Quantum Center of Quantum System Accelerator, and the National Institute of Standards and Technology. KH is supported by the Swiss National Science Foundation (SNSF) through Grant No. 239143. This work is also supported by German Federal Ministry of Research, Technology and Space (BMFTR) Quantum Future II Grant ``NuQuant'' under grant number 13N16295A. 

Certain commercial equipment and materials are identified in this paper for the purpose of technical communication. Such identification does not imply recommendation or endorsement by the National Institute of Standards and Technology, nor does it imply that the materials or equipment identified are necessarily the best available for the purpose.

The authors declare no conflicts of interest.
\end{acknowledgments}

\section*{Data Availability}
The data in this article are available upon reasonable request from the authors.

\appendix

\renewcommand\thefigure{A\arabic{figure}}    
\setcounter{figure}{0}   

\section{\label{app:cavity_design}Cavity design}
The resonator for intracavity SHG has a bowtie configuration as shown in Figure~\ref{fig1:optical_setup}b(Agile Optic GmbH, custom design). It consists of a plane incoupling mirror (M1) of reflectivity $90.04~\%$ (See Appendix~\ref{app:cavity_characterization}), a high reflectivity (HR) plane piezo mirror (M2) and two HR concave mirrors (M3 and M4) with radii of curvature $R=75~\textrm{mm}$. The total length of the cavity is $d = 514~\textrm{mm}$, with the optical path length $d_{2} = 88.5~\textrm{mm}$ (M3 $\rightarrow$ M4) and $d_1 = 425.5~\textrm{mm}$ (M4 $\rightarrow$ M1 $\rightarrow$ M2 $\rightarrow$ M3). This configuration of mirror spacings leads to a free spectral range (FSR) of $0.584~\textrm{GHz}$. Along with the chosen mirror curvatures, focal spot radii of $w_1 = 103~\mu\textrm{m}$ (horizontal) $142~\mu\textrm{m}$ (vertical) between mirrors M1-M2 and $w_0 = 22.2~\mu\textrm{m}$ between mirror M3-M4 are obtained. The doubling crystal of dimensions $4 \times 3 \times 2.65~\textrm{mm}$ (width $\times$ height $\times$ length) is placed at the latter focal spot and the temperature of the crystal mount is actively stabilized in the range between 20-145\textsuperscript{o}C to optimize the conversion efficiency. This combination of crystal length and waist yield a Boyd-Kleinman parameter $h(\xi)$ of $0.24$, where $\xi = L/2z_R$ is the ratio of the crystal length to the confocal parameter. A Boyd-Kleinman parameter can have a value from 0 to 1.068 (for $\xi \approx 2.84$) and takes into account the trade-off between tight focusing to maximize fundamental intensity and crystal length available for nonlinear conversion\cite{boyd1968parametric}. Furthermore, this combination of curved mirrors and spacings is chosen so that the parameters $g_1 = -4.67$ and $g_2 = -0.18$ (where $g_i = (1-d_i/R)$) satisfy the cavity stability condition ($0 \leq g_1g_2 \leq 1$)\cite{kogelnik1966laser}. Intracavity fundamental light incident on the crystal generates VUV light which along with the fundamental is incident on a dichroic mirror. The dichroic element is designed to reflect only the VUV and is at Brewster angle for the p-polarized fundamental light. The crystal axis is oriented such that largest VUV powers can be produced with p-polarized fundamental light. The resulting VUV light is also p-polarized and measured using a photomultiplier tube (PMT, Hamamatsu Photonics R1081) after passing through 2 VUV line filters (Acton Optics, 147-N-1D) for background suppression of the fundamental. The filters have a transmission of around $20\%$ for 148.4~nm and $0.77\%$ for 296.8~nm (See Appendix~\ref{app:filter_characterization}) and the dichroic reflects $63\%$ of the incident VUV light. These values are used to quote the generated VUV power and conversion efficiency. The cavity is an upgraded version with a smaller focal spot and higher finesse enabled by the dichroic outcoupling scheme compared to the prism-pair approach used in \cite{subramanian2026generation}.

To ensure that the cavity is resonant with the fundamental laser radiation, its length is actively stabilized using a piezo element mounted behind mirror M2. The phase accumulated by the reflected signal across the cavity resonance is dispersive and changes from negative to positive. Since the cavity is designed for p-polarized fundamental light and the dichroic mirror at Brewster angle acts like a polarizing element, the configuration is ideally suited for a Hänsch Couillaud lock\cite{hansch1980laser}. In this scheme, the dispersive phase change is only accumulated by the p- while the s-polarization does not. This leads to a change in the polarization ellipticity from left to right across the resonance which is detected by a series of $\lambda/4$, $\lambda/2$, PBS and a differential measurement.
   
\section{\label{app:cavity_characterization}Cavity characterization}

\begin{figure}
    \centering
    \includegraphics[width=0.95\linewidth]{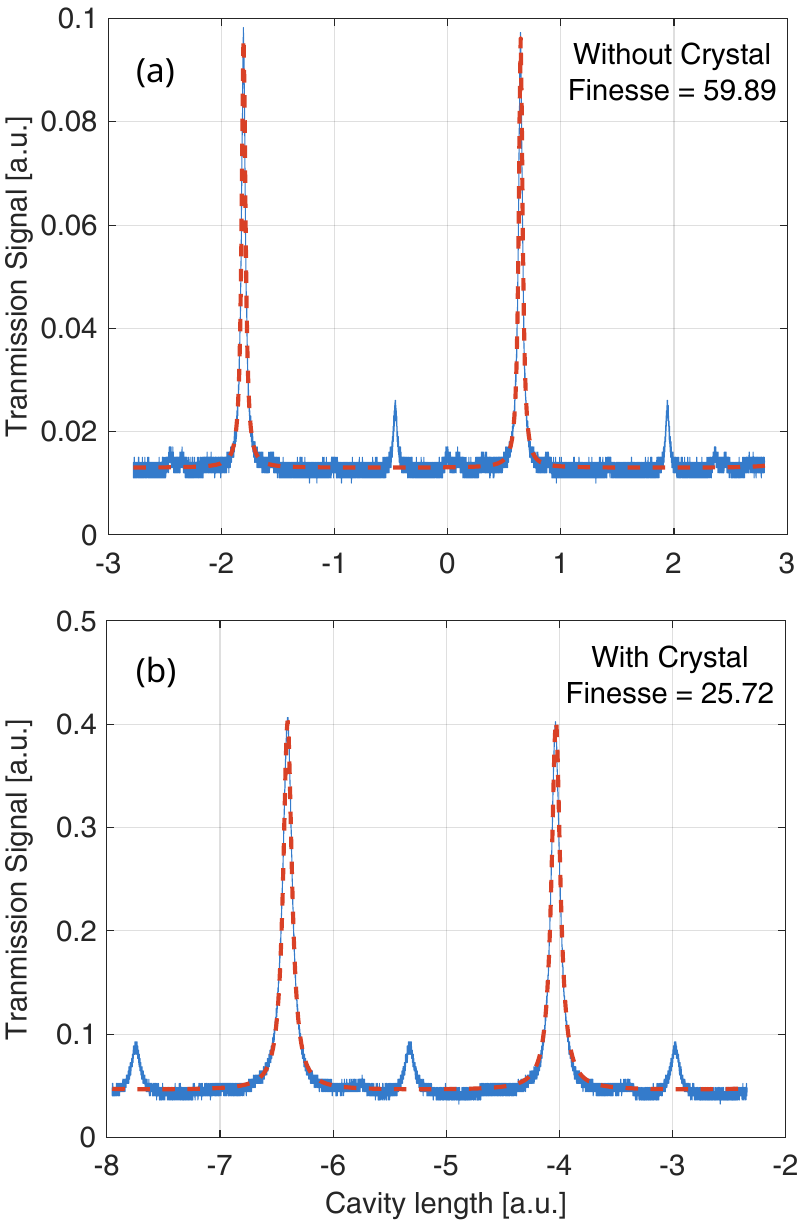}
    \caption{\textbf{Measurement of cavity finesse.} The finesse of the enhancement resonator is measured (a) without and (b) with the crystal. To get the finesse, the cavity length is scanned and the resulting transmission signal is recorded. The transmission signal is proportional to $\left( 1 + \frac{4\mathcal{F}^2}{\pi^2} \mathrm{sin}^2(\frac{\delta}{2})\right)^{-1}$, where $\mathcal{F}$ is the cavity finesse and $\delta$ is the cavity round trip phase. Using such a fit, the cavity finesse is extracted. As explained in the text below, with the value of finesse without the crystal the reflectivity $R = 90.04~\%$ of the incoupling mirror can be extracted. A subsequent measurement of the finesse with the crystal yields a crystal transmission of $T_c = 87.00~\%$.}
    \label{fig_app1:cavity_finesse}
\end{figure}
The circulating intracavity power inside the bowtie resonator with a nonlinear crystal is given by
\begin{equation}
    P_{ic} =  A \times \frac{1}{1 + \frac{4\mathcal{F}^2}{\pi^2}\mathrm{sin}^2\left(\frac{\delta}{2}\right)} \times P_{in}
    \label{eqn_app1:intracavity_power}
\end{equation}
where $A$ is the cavity power enhancement factor and is given by
\begin{equation}
    A = \frac{1-R}{(1-\sqrt{R~T_c})^2}
    \label{eqn_app1:enhancement_factor}
\end{equation}
$R$ is the reflectivity of the incoupling mirror, $T_c$ the transmission of the fundamental light through the crystal, $\delta$ the cavity round trip phase, $P_{in}$ the input power incident on the cavity and the finesse $\mathcal{F}$ is given by
\begin{equation}
    \mathcal{F} = \frac{\pi~(R~T_c)^{1/4}}{1-\sqrt{R~T_c}}
    \label{eqn_app1:finesse}
\end{equation}
As seen in \ref{eqn_app1:intracavity_power}, $P_{ic}$ depends on three terms. The first term, cavity enhancement factor $A$, depends only on how the loss in each cavity round trip $(1-T_c)$ is compensated by light coupled into the cavity $(1-R)$ embodying the impedance matching condition and will be described later. The second term encapsulates the cavity resonance condition and the contrast of this peak as a function of $\delta$ is related to the finesse $\mathcal{F}$, and thereby $R$ and $T_c$. This term will be addressed first since extracting $R$ and $T_c$ are also important for determining how well the impedance matching condition is satisfied. The third term indicates that $P_{ic}$ grows linearly with $P_{in}$.

To experimentally determine $\mathcal{F}$, the cavity length is scanned using the piezo element on mirror M2 effectively scanning $\delta$ to within a constant. A small amount of light leaking through mirror M3 as shown in Figure~\ref{fig1:optical_setup} is used to obtain the $P_{ic}$ to within a constant. The resulting signal on the photodiode is shown in Figure~\ref{fig_app1:cavity_finesse}. In the absence of the crystal ($T_c^{(0)} = 100~\%$), a measurement of $\mathcal{F}$ directly yields $R=90.04~\%$ using Equation~\ref{eqn_app1:finesse}. Now that $R$ is known, a second measurement of $\mathcal{F}$ with the crystal (this time reduced due to crystal transmission losses) yields $T_c = 87.00~\%$ using the same Equation.

\begin{figure}
    \centering
    \includegraphics[width=0.95\linewidth]{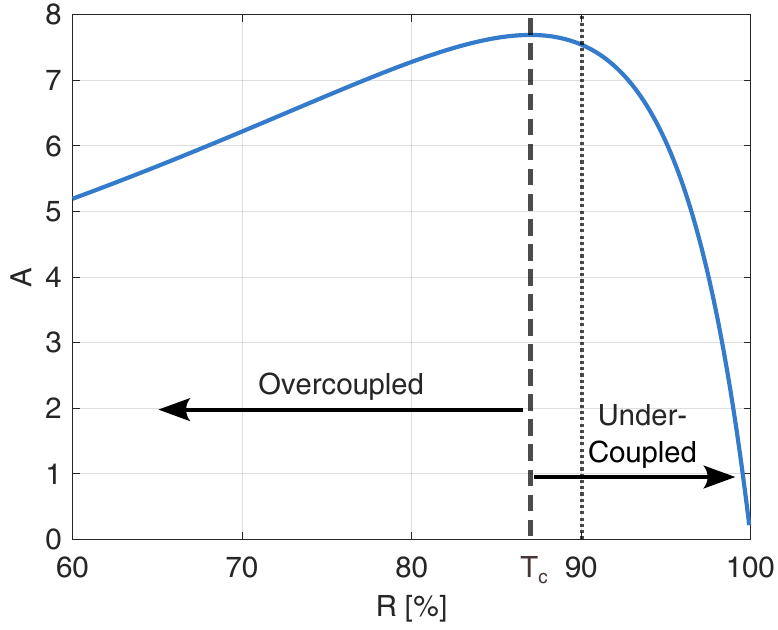}
    \caption{\textbf{Cavity enhancement and impedance matching.} A plot of the cavity enhancement factor $A$ (Equation~\ref{fig_app2:impedance_matching})as a function of the incoupling mirror reflectivity (blue, solid line). The enhancement factor is maximized when the intracavity losses ($1-T_c$), mostly arising from reflections of the uncoated crystal, is compensated by light coupled into the cavity ($1-R$). Correspondingly two regimes can be identified - the overcoupled regime when $(1-R) > (1-T_c)$ and undercoupled when $(1-R) < (1-T_c)$. The transmission of the crystal used in this work ($T_c = 87.00~\%$) is indicated using the vertical line (black, dashed) and constraints the incoupling mirror reflectivity for impedance matching. With an incoupling mirror reflectivity of $R=90.04~\%$ (vertical black dotted line), we achieve an enhancement factor of $98.02~\%$ of the maximum possible (7.69) for the crystal used in this work. The incoupling mirror reflectivity corresponds to a slightly undercoupled value.}
    \label{fig_app2:impedance_matching}
\end{figure}

Evaluating the first term in Equation~\ref{eqn_app1:intracavity_power} gives the enhancement factor $A$. The enhancement factor depends on how well the intracavity losses given by $(1-T_c)$ are compensated by light coupled into the cavity $(1-R)$. The situation is illustrated in Figure~\ref{fig_app2:impedance_matching} for crystal transmission $T_c = 87.00~\%$ obtained from the finesse measurements. The plot shows how the enhancement factor varies as the cavity incoupling mirror reflectivity is varied for the given intracavity loss. The cavity enhancement factor reaches its maximum when the $R$ matches $T_c$ (vertical black dashed line). When the intracavity losses are lower than the light coupled in, that is $(1-T_c) < (1-R)$, the cavity is over-coupled. On the contrary when the intracavity losses exceed the light coupled into the cavity, $(1-T_c) > (1-R)$, the enhancement factor falls rapidly marking the under-coupled regime. For the measurements presented in this work ($R=90.04~\%$, $T_c = 87.00~\%$) the cavity is slightly under-coupled yielding an enhancement factor of 7.54 which is $98.02~\%$ of the maximum possible enhacement factor of 7.69.

\section{\label{app:vuv_measurement}VUV Power Measurement}
\begin{figure}
    \centering
    \includegraphics[width=0.95\linewidth]{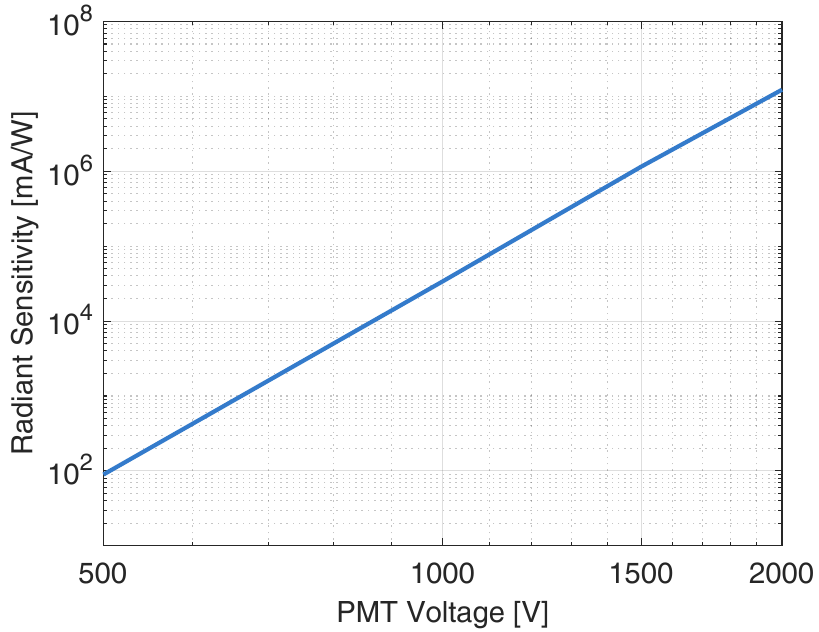}
    \caption{\textbf{Radiant sensitivity as a function of PMT voltage for 148.4~nm radiation.} The intracavity SHG process results in a large span of generated VUV powers. In order to have a large dynamic range for the measurement, depending on the VUV power the voltage of the PMT is changed. A voltage range of 700 to 1400~V, corresponding to anode radiant sensitivities of {1596.80~mA/W} to {631935.53~mA/W} for 148.4~nm radiation, is used for the measurements presented in this work. Using a transimpedance gain of $10^5~\textrm{V/A}$ and the anode radiant sensitivities, the VUV power can be directly extracted from the measured voltage at the transimpedance amplifier.}
    \label{fig_app3:radiant_sensitivity}
\end{figure}
A PMT (Hamamatsu R1081) is used to readout the generated VUV power. The photoelectrons incident on the CsI coated cathode are amplified through a series of 10-dynode stages. Each dynode has a higher voltage compared to the previous one and is driven by a voltage divider. The resulting amplified photocurrent at the anode is converted to a voltage using a trans-impedance amplifier (Femto DHPCA-100) with a gain setting of $10^5~\textrm{V/A}$. The gain of the PMT and in turn its anode radiant sensitivity (mA/W) depends on the voltage setting. A suitable voltage for the PMT is chosen so that the PMT is neither saturated nor its current low for operating in the DC mode. For the measurements presented in this work, a voltage setting of 700 to 1400~V is chosen and this is sufficient to measure the range of generated powers. These voltages lead to a gain in the range of 113.0 to 44735.9 and a radiant sensitivity of {1596.80~mA/W} to {631935.53~mA/W}\cite{hamamatsu_r1081testreport}. A plot of the radiant sensitivity as a function of the PMT voltage is shown in Figure~\ref{fig_app3:radiant_sensitivity}. 

\section{\label{app:filter_characterization}Filter transmission characterization}
\begin{figure}
    \centering
    \includegraphics[width=0.95\linewidth]{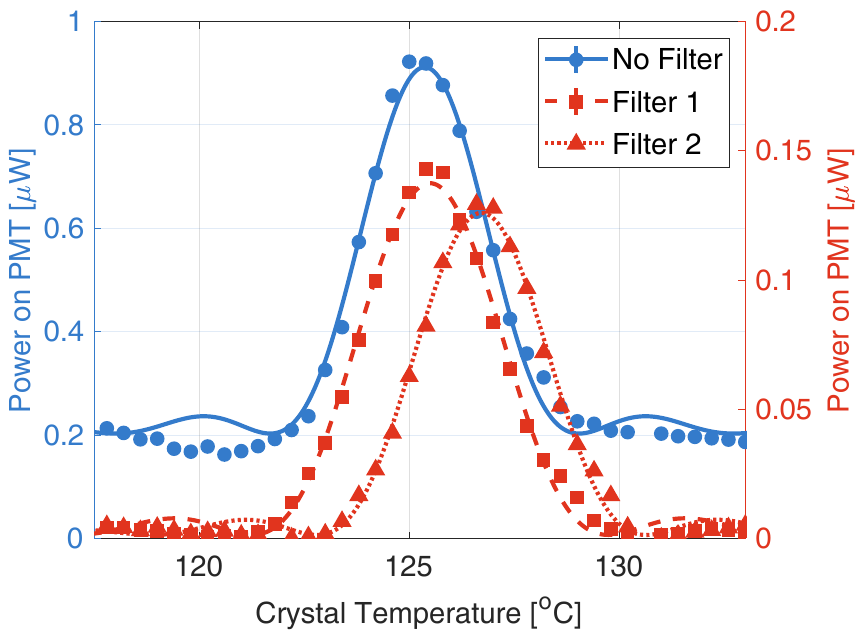}
    \caption{\textbf{Filter transmission characterization at 148.4~nm.} In order to characterize the line filter transmission at 148.4~nm, a set of three measurements with a temperature scan is performed - (1) No filter (blue round data points with solid line, axis on the left), (2) Filter 1 alone (red square data points with dashed line, axis on the right), and (3) Filter 2 (red triangular data points with dotted line, axis on the right). The VUV transmission of each individual filter is extracted by comparing the amplitudes of the $\textrm{sinc}^2$ fits after subtracting out the offset which arises only due to the background 296.8~nm light. This results in a VUV transmission of ${(19.20\pm1.38)~\%}$ for Filter-1 and ${(17.58\pm1.25)~\%}$ for Filter-2. Comparing the offsets of the $\textrm{sinc}^2$ function yields the transmission of the filters for the fundamental light and are ${(0.72\pm0.69)~\%}$ for Filter-1 and ${(0.71\pm0.57)~\%}$ for Filter-2. The error bars indicate $95\%$ confidence intervals from the $\textrm{sinc}^2$ plus offset fits.}
    \label{fig_app4:filter_characterization}
\end{figure}
Two VUV-line filters (Acton Optics, 147-N-1D) were used before the PMT for background suppression of the fundamental 296.8~nm light even though the PMT is solar blind and has low quantum efficiencies at these wavelengths. The transmission of each of these filters was characterized by measuring the VUV power with a temperature scan for 3 configurations - (1) No Filters, (2) Filter-1 alone, and (3) Filter-2 alone before the PMT. A temperature scan was done instead of a single measurement since with opening the vacuum chamber each time we expected small temperature changes at which maximum VUV power was produced. The results are shown in Figure~\ref{fig_app4:filter_characterization}. Each of the temperature scans is fit with a $\textrm{sinc}^2$ function plus offset. The offset is needed to account for residual nearly constant background light due to the fundamental. Comparing the amplitudes of the $\textrm{sinc}^2$ fit with and without the filter yields the transmission for 148.4~nm light, and is ${(19.20\pm1.38)~\%}$ for Filter-1 and ${(17.58\pm1.25)~\%}$ for Filter-2. On the other hand, the ratio of the offsets with and without the filter allows us to infer the transmission for the fundamental light, and is ${(0.72\pm0.69)~\%}$ for Filter-1 and ${(0.71\pm0.57)~\%}$ for Filter-2. The error bars for both the 148.4~nm and 296.8~nm transmission indicate $95\%$ confidence intervals obtained from the fit.


\bibliography{References}

\end{document}